\documentclass[letterpaper]{article}
\usepackage[preprint]{aaai2027}

\usepackage[hyphens]{url}
\usepackage{graphicx}
\usepackage{natbib}
\usepackage{caption}
\usepackage{amsmath}
\usepackage{booktabs}
\usepackage{xcolor}

\definecolor{aaaiImprove}{RGB}{0,128,0}
\definecolor{aaaiWorse}{RGB}{192,0,0}
\definecolor{aaaiNeutral}{RGB}{105,105,105}
\newcommand{\gain}[1]{\textcolor{aaaiImprove}{#1}}
\newcommand{\loss}[1]{\textcolor{aaaiWorse}{#1}}
\newcommand{\neutral}[1]{\textcolor{aaaiNeutral}{#1}}

\title{DriftNC: Controlling New-Family Discovery for Long-Term Malware Adaptation}
\author{
    Jie Cai\textsuperscript{1},
    Yurong Hao\textsuperscript{2},
    Jian Wang\textsuperscript{1},
    Jiqiang Liu\textsuperscript{1}\corresponding
}
\affiliations{
    \textsuperscript{1}Beijing Jiaotong University, Beijing, China\\
    \textsuperscript{2}Nanyang Technological University, Singapore\\
    \texttt{caijie@bjtu.edu.cn}, \texttt{Yurong.hao@ntu.edu.sg}\\
    \texttt{wangjian@bjtu.edu.cn}, \texttt{jqliu@bjtu.edu.cn}
}

\begin{document}
\raggedbottom

\maketitle

\begin{abstract}
Learning-based malware detectors face concept drift as benign and malicious software evolve, causing known malware families to evolve and new families to emerge. Active learning mitigates this problem by selecting a limited number of incoming samples for annotation and model updates. Timely new-family discovery is important because it may expose emerging threat patterns absent from known malware families. However, under a fixed annotation budget, emphasizing discovery may not improve long-term adaptation, because selected malware samples may also consolidate discovered families and adapt to evolving known families. Thus, discovery capability does not necessarily imply long-term adaptation value. To study and control this trade-off, we introduce DriftNC, a selection-only plug-in that constructs a family-aware discovery score by appending a neural collapse (NC)-inspired projection to the detector's native embedding. DriftNC-Q assigns a fixed budget quota to the discovery-oriented ranking and uses the base ranking for the remainder, whereas DriftNC-F fuses the discovery and base scores into a joint ranking. We evaluate DriftNC through held-out experiments on Drebin and monthly adaptation on APIGraph with four learners. DriftNC-F increases mean AUC from 91.8\% to 92.9\% and mean Acc@100 from 80.2\% to 88.6\% in the held-out setting. In monthly adaptation, modest discovery allocation increases the number of discovered families and can shorten recovery delay, while pure discovery reduces long-term detection performance. Our results show that new-family discovery should be controlled rather than maximized, preserving selections for consolidation and known-family adaptation.
\end{abstract}

\section{Introduction}
Android malware can compromise sensitive data and financial assets at ecosystem scale \cite{bakour2019android,razgallah2021survey}. 
Learning-based Android malware detectors strengthen this defense by modeling application features and behaviors \cite{arp2014drebin,onwuzurike2019mamadroid,zhang2020apigraph}. 
As benign and malicious software evolve, detector effectiveness degrades over time, causing known malware families to change and new families to emerge.
This phenomenon is commonly known as concept drift~\cite{gama2014survey,tam2017evolution,allix2015timeline,pendlebury2019tesseract,avllazagaj2021malware,barbero2022transcendent,chen2023continuous}. 

Active learning mitigates concept drift by selecting a limited number of incoming applications for annotation and model updates \cite{settles2009active}. This budgeted setting is necessary because malware analysis is costly, and the volume of incoming applications can far exceed the available annotation budget \cite{yang2021cade,chen2023continuous,mcfadden2026drmd}. 
At the family level, the same budget must address two forms of drift: \emph{inter-class drift}, where new families emerge, and \emph{intra-class drift}, where known families evolve \cite{he2025dream}.
These two forms place different demands on selected malware samples.
In long-term active learning, the first annotated sample from a previously unseen family enables new-family discovery; subsequent samples from that family support new-family consolidation; and samples from families in the initial training set support known-family adaptation.
New-family discovery is therefore an incomplete objective by itself, because discovering a family does not indicate whether sufficient annotation budget remains for its subsequent consolidation and for adaptation to evolving known families.

Existing active learning methods usually set annotation priority from prediction uncertainty or distributional deviation \cite{barbero2022transcendent,mcfadden2026drmd,yang2021cade,chen2023continuous}. 
These signals are useful for selecting hard or shifted samples, yet they do not explicitly control how much of a fixed annotation budget should follow new-family discovery.
As a result, it remains unclear when increasing new-family discovery improves long-term adaptation and when it reduces the labels needed for new-family consolidation, known-family adaptation.

In this work, we study new-family discovery as a controlled selection channel.
We introduce \emph{DriftNC}, a selection-only plug-in that constructs a neural collapse (NC)-shaped selection space from the learner's native embedding and derives a discovery score for samples poorly explained by known family geometry.
\emph{DriftNC} then controls how this discovery score is used. \emph{DriftNC-Q} assigns a hard quota of the annotation budget to this score and uses the learner's base score for the remainder. \emph{DriftNC-F} applies soft score fusion to combine the discovery score with the base score.

We evaluate DriftNC through held-out-family experiments on Drebin and monthly adaptation on APIGraph. In the held-out setting, DriftNC-F increases mean Acc@100 from \(80.2\%\) to \(88.6\%\), showing that the discovery score can prioritize new-family samples before model updating. In monthly adaptation, a modest quota shortens the average recovery delay of new-family malware by 0.48 months, whereas pure discovery lengthens it by 2.65 months.

In summary, this work makes three contributions:
\begin{itemize}
    \item \textbf{A fixed-budget view of new-family discovery.} We define selected malware as one of three roles: new-family discovery, new-family consolidation, or known-family adaptation, so new-family discovery can be measured separately from long-term adaptation value.
    \item \textbf{A selection-only controller for discovery-oriented selection.} We introduce DriftNC, which leaves the detector architecture, prediction space, and update rule unchanged, attaches a family-aware discovery score to the learner's native embedding, and controls use of that score through hard quota (DriftNC-Q) or soft score fusion (DriftNC-F).
    \item \textbf{A controlled-discovery finding.}
    Held-out-family and monthly adaptation experiments show that modest discovery allocation can improve new-family ranking and coverage, whereas discovery-only selection will reduce long-term detection performance.
\end{itemize}

\section{Related Work}
\subsection{Active Learning for Malware Drift}

Time-aware malware evaluation shows that random train--test mixing can hide model aging and overstate long-term detector performance \cite{allix2015timeline,pendlebury2019tesseract,arp2022dos}. Active learning and drift adaptation address this problem by selecting incoming applications for annotation before updating the detector \cite{settles2009active}. Existing learners differ mainly in the score or policy used for selection. Transcendent uses conformal nonconformity for unreliable temporal predictions \cite{jordaney2017transcend,barbero2022transcendent}; DRMD formulates malware detection as a one-step decision process and trains a deep reinforcement learning policy to classify or reject high-risk samples for labeling \cite{mcfadden2026drmd}; CADE uses contrastive distance to known-class representations for drift candidates \cite{yang2021cade}; HCC pairs hierarchical contrastive learning with pseudo-loss uncertainty \cite{chen2023continuous}; and DREAM builds behavior-aware representations for known-family evolution and new-family emergence \cite{he2025dream}. These signals select hard, shifted, or rejected samples, leaving open how much of the same annotation budget should follow new-family discovery.

\subsection{Neural Collapse and OOD Detection}

Out-of-distribution (OOD) detection often scores whether a sample is explained by in-distribution features; deep nearest-neighbor methods show that distance from such features is useful for OOD detection \cite{sun2022out}. Neural collapse (NC) gives a class-geometry view: late-training features concentrate around class means, and centered class means approach a simplex equiangular tight frame (ETF) \cite{papyan2020prevalence}. Prior work links L2-normalized, NC-like, or ETF-shaped representations to stronger in-distribution (ID)--OOD separation and notes a tension between detection-oriented collapse and feature diversity \cite{haas2022linking,wu2025pursuing,harun2025controlling}.

\section{Problem Formulation}
\subsection{Setting and Notation}

We study binary malware detection with monthly annotation and model updates. At period \(t\), a base learner has labeled data \(L_t=\{(x_i,y_i,g_i)\}\), receives incoming data \(U_t=\{x_j\}\), and has an annotation budget \(B\), where \(i\) and \(j\) index labeled and incoming samples. The detector label is \(y_i\in\{0,1\}\), where 0 denotes benign and 1 denotes malware. For malware, \(g_i\) records the family label after annotation; benign applications use the reserved geometry label \texttt{benign}. The learner consists of an encoder \(f_\theta\), a prediction head \(c_\omega\), a base selector, and an update rule \({\cal R}\). The encoder produces the native embedding \(z=f_\theta(x)\), the detector predicts \(c_\omega(z)\), and the base selector assigns a base score \(s_{\rm base}(x)\). We use \({\rm Top}_b(A;s)\) to denote the \(b\) highest-scored samples from candidate set \(A\). The base selector returns
\begin{equation}
\label{eq:base-selection}
S_t^{\rm base}={\rm Top}_{B}(U_t;s_{\rm base}),
\quad S_t^{\rm base}\subseteq U_t,\ |S_t^{\rm base}|\leq B .
\end{equation}
After annotation, the selected batch \(S_t\) is added to \(L_t\), and \({\cal R}\) updates the learner. For the base learner, \(S_t=S_t^{\rm base}\); for DriftNC, \(S_t\) is defined by its control rule.

\subsection{Malware Roles Under a Fixed Budget}

Selected malware samples have more than a new-family yes/no status. Under the same annotation budget, one malware sample can discover a new family, consolidate a family discovered after training, or adapt an initial known family. We separate these roles to measure new-family discovery apart from later adaptation value. Let \(\mathcal{G}_t\) be the malware families already represented in \(L_t\) before selection at period \(t\), and let \(\mathcal{G}_0\) be the initial malware-family set. For an annotated malware sample from family \(g\), we define:
\begin{equation}
\label{eq:malware-roles}
\begin{aligned}
\textit{new-family discovery} &: g\notin\mathcal{G}_t,\\
\textit{new-family consolidation} &: g\in\mathcal{G}_t\setminus\mathcal{G}_0,\\
\textit{known-family adaptation} &: g\in\mathcal{G}_0.
\end{aligned}
\end{equation}
The three roles connect selected malware to family-level drift. New-family discovery reveals inter-class drift by bringing \(g\notin\mathcal{G}_t\) into the labeled set; \(G_{\rm disc}\) counts that family once. New-family consolidation captures post-discovery learning for families in \(\mathcal{G}_t\setminus\mathcal{G}_0\), helping reduce their later recovery delay. Known-family adaptation captures intra-class drift within initial known families in \(\mathcal{G}_0\). Family labels are unavailable before annotation and are used only to assign roles and update \(\mathcal{G}_{t+1}\) after selection.

\section{Method}
\subsection{Overview}

\begin{figure*}[t]
    \centering
    \includegraphics[width=0.99\textwidth]{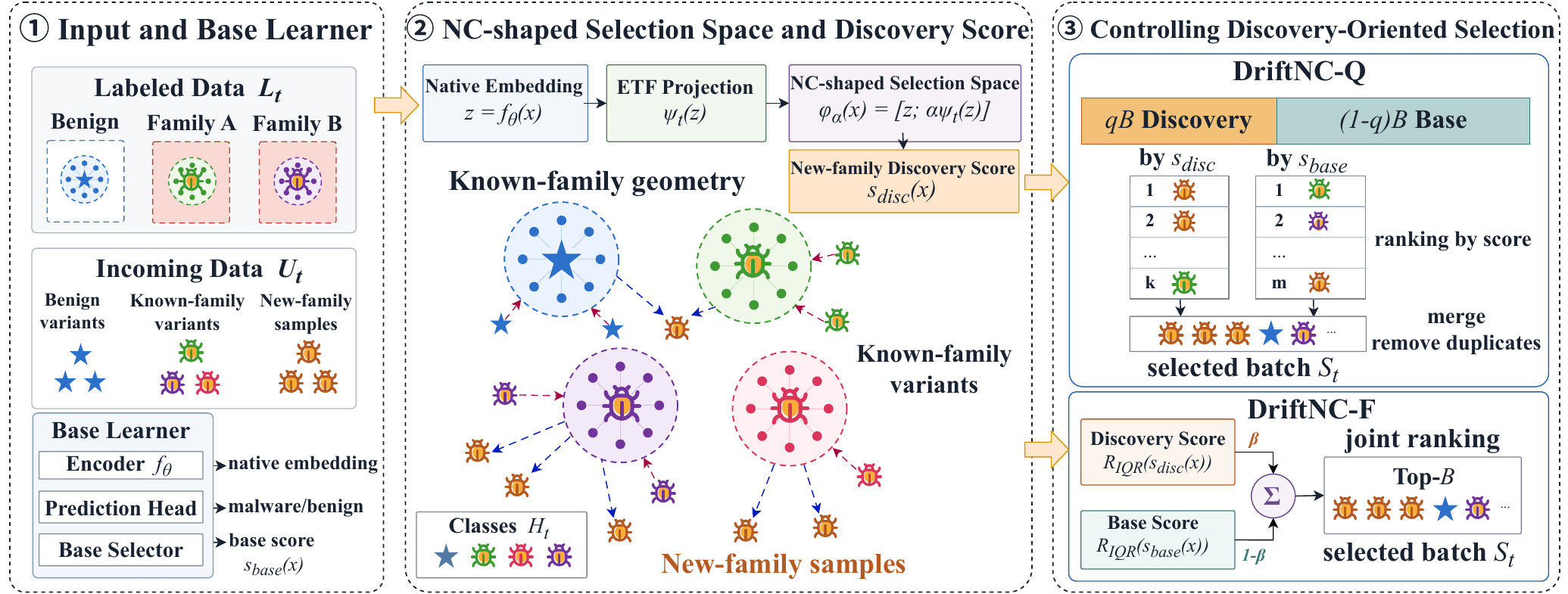}
    \caption{Overview of DriftNC. The base learner provides native embeddings and base scores. DriftNC forms an NC-shaped selection space with an ETF projection, computes a discovery score from known-family and benign geometry, and controls its use through hard quota (DriftNC-Q) or soft score fusion (DriftNC-F).}
    \label{fig:driftnc-method}
\end{figure*}

Figure~\ref{fig:driftnc-method} presents the DriftNC workflow. Given the learner's native embedding and base score, DriftNC constructs an NC-shaped selection space, derives a discovery score, and controls how that score enters selection through hard quota or soft score fusion.

\subsection{Input and Base Learner}
At period \(t\), DriftNC retain labeled train data \(L_t=\{(x_i,y_i,g_i)\}\), incoming data \(U_t=\{x_j\}\), and annotation budget \(B\). The base learner exposes an encoder \(f_\theta\), a prediction head, and a base selector. For each application \(x\), the encoder gives the native embedding \(z=f_\theta(x)\in{\bf R}^d\), where \(d\) is the embedding dimension, and the base selector gives \(s_{\rm base}(x)\); larger values indicate higher annotation priority under the original learner. Without DriftNC, the learner selects \(S_t^{\rm base}={\rm Top}_B(U_t;s_{\rm base})\). DriftNC uses the same interface only for selection and leaves the detector update unchanged.

\subsection{NC-shaped Selection Space and Discovery Score}

DriftNC converts the OOD view of malware drift into a discovery score.
CADE treats drift samples as the arrival of a class absent from training and detects such samples by asking whether known classes explain them poorly \cite{yang2021cade}. 
If new-family samples can be viewed as poorly explained by known classes, distance-based OOD detection provides a direct scoring principle: samples far from known in-distribution features are more likely to be OOD \cite{sun2022out}. 
Prior work also links simplex ETF geometry and controlled NC with stronger OOD separation \cite{haas2022linking,harun2025controlling,wu2025pursuing}. 
DriftNC therefore appends an ETF projection to the learner's native embedding and computes the discovery score in this NC-shaped selection space.

\textbf{Geometry labels.} DriftNC assigns each annotated malware family its own geometry label and retains benign applications as one additional class:
\begin{equation}
\label{eq:geometry-label}
h_i =
\begin{cases}
\texttt{benign}, & y_i=0,\\
g_i, & y_i=1.
\end{cases}
\end{equation}
Let \(H_t=\{h_i:(x_i,y_i,g_i)\in L_t\}\) denote the observed geometry classes and \(C_t=|H_t|\). Thus, \(H_t\) captures family-level geometry; binary labels remain detector targets. Pool-family labels enter \(H_t\) only after annotation.

\textbf{ETF projection.} Class directions can be dominated by head families. To provide every observed geometry class with an equal-angle reference direction, we define the canonical simplex ETF as
\begin{equation}
\label{eq:simplex-etf}
E_t={\rm rownorm}\left(I_{C_t}-\frac{1}{C_t}{\bf 1}{\bf 1}^{\top}\right),
\end{equation}
where \({\rm rownorm}\) normalizes each row to unit norm, \(I_{C_t}\) is the class matrix, \({\bf 1}\) is the all-ones vector, and row \(e_h\) is the target for geometry class \(h\). Retraining the native embedding solely to impose this geometry would alter the base learner. We instead fit a regularized post-hoc map, which also stabilizes estimates from small families. For \(z_i=f_\theta(x_i)\), let \(\tilde z_i=[z_i;1]\) include an affine bias, and obtain the projection matrix \(P_t\in{\bf R}^{(d+1)\times C_t}\) by
\begin{equation}
\label{eq:projection-fit}
\begin{aligned}
P_t = \arg\min_P\quad &
\displaystyle\sum_{i:(x_i,y_i,g_i)\in L_t}
\|\tilde z_iP-e_{h_i}\|_2^2\\
&{}+\alpha^{-1}\|P\|_F^2 .
\end{aligned}
\end{equation}
Here \(\|\cdot\|_F\) is the Frobenius norm.
Projection norms depend on the encoder scale and the number of observed families. We therefore normalize the ETF projection before combining it with the native embedding:
\begin{equation}
\label{eq:etf-projection}
\psi_t(z)=
\frac{\tilde zP_t}
{\|\tilde zP_t\|_2+\epsilon},
\quad z=f_\theta(x),\quad \tilde z=[z;1],
\end{equation}
where \(\epsilon>0\) is a small constant.
DriftNC forms the NC-shaped selection space by appending this projection to the native embedding:
\begin{equation}
\label{eq:nc-shaped-space}
\varphi_\alpha(x)=[z;\alpha\psi_t(z)] .
\end{equation}
The strength \(\alpha>0\) controls the ETF contribution; \(\alpha=0\) bypasses projector fitting and gives the native space \(\varphi_0(x)=z\). The projection shapes only the selection space, and the detector continues to use its native embedding, objective, and update rule.

\paragraph{Known-family geometry.} Family labels are unavailable before annotation, so DriftNC first summarizes each labeled malware family and the benign class with a prototype in the NC-shaped selection space:
\begin{equation}
\label{eq:family-prototype}
\mu_h=\frac{1}{|L_{t,h}|}
\sum_{(x_i,y_i,g_i)\in L_{t,h}}\varphi_\alpha(x_i),
\end{equation}
where \(L_{t,h}\) contains labeled samples with geometry label \(h_i=h\). Let \(d_{i,h}=\|\varphi_\alpha(x_i)-\mu_h\|_2\). Its class median is \(m_h\), and its scaled median absolute deviation (MAD) is
\(r_h=1.4826\,{\rm median}_i|d_{i,h}-m_h|\).

\paragraph{Discovery score.} We standardize each pool-to-prototype deviation with within-class statistics:
\begin{equation}
\label{eq:robust-deviation}
a_h(x)=
\frac{\left|\|\varphi_\alpha(x)-\mu_h\|_2-m_h\right|}
{\max\{r_h,\epsilon\}}.
\end{equation}
To keep the score local without relying on one nearest class, we average the \(k\) best known-geometry explanations. Let \({\cal N}_k(x)\) contain the \(k\) geometry classes with the smallest \(a_h(x)\); then
\begin{equation}
\label{eq:discovery-score}
s_{\rm disc}(x)=\frac{1}{k}\sum_{h\in{\cal N}_k(x)}a_h(x),
\end{equation}
with \(k=3\) by default. A high \(s_{\rm disc}\) means that even the best-matching known family or benign geometries explain \(x\) poorly.

\subsection{Controlling Discovery-Oriented Selection}

\textbf{DriftNC-Q: hard quota.} The discovery score alone does not specify how much of a fixed annotation budget should use it. DriftNC-Q makes this allocation explicit by splitting the budget into the \(qB\) and \((1-q)B\) in Figure~\ref{fig:driftnc-method}. Let \(q\in[0,1]\) denote the discovery quota and reserve
\begin{equation}
\label{eq:quota-budget}
B_{\rm disc}=\lceil qB\rceil,
\qquad B_{\rm base}=B-B_{\rm disc}.
\end{equation}
It first ranks \(U_t\) by \(s_{\rm disc}\), then ranks the remaining candidates by \(s_{\rm base}\), merges the two rankings, and removes duplicates:
\begin{equation}
\label{eq:quota-selection}
\begin{aligned}
S_{\rm disc}^{\rm Q} &= {\rm Top}_{B_{\rm disc}}(U_t;s_{\rm disc}),\\
S_{\rm base}^{\rm Q} &= {\rm Top}_{B_{\rm base}}(U_t\setminus S_{\rm disc}^{\rm Q};s_{\rm base}),\\
S_t^{\rm Q} &= S_{\rm disc}^{\rm Q}\cup S_{\rm base}^{\rm Q}.
\end{aligned}
\end{equation}
If one score cannot fill its allocation, the other supplies the remainder. The boundaries \(q=0\) and \(q=1\) recover the base selector and discovery-only selection, respectively. Thus, \(q\) is an interpretable hard quota for the discovery score. The number of selected new-family samples remains data-dependent.

\textbf{DriftNC-F: soft score fusion.} A hard quota remains fixed across pool conditions and is less responsive to changing score distributions. DriftNC-F normalizes the discovery score and base score, combines them by \(\beta\) and \(1-\beta\), and selects the top-\(B\) applications by the joint ranking. Because the two scores can have incompatible scales and outliers, let \(R_{\rm IQR}\) apply \(\log(1+\max\{s,0\})\) elementwise, subtract the pool median, and divide by the pool interquartile range (IQR) with an \(\epsilon\) floor. The fused score is
\begin{equation}
\label{eq:fused-score}
\begin{aligned}
s_{\rm fuse}(x)=&
\beta R_{\rm IQR}(s_{\rm disc}(x))\\
&{}+(1-\beta)R_{\rm IQR}(s_{\rm base}(x)),
\qquad 0\leq\beta\leq1.
\end{aligned}
\end{equation}
DriftNC-F then returns
\begin{equation}
\label{eq:fusion-selection}
S_t^{\rm F}={\rm Top}_{B}(U_t;s_{\rm fuse}).
\end{equation}
The weight \(\beta\) controls the soft contribution of the discovery score, and the realized discovery proportion is determined by the pool distribution. DriftNC-F is a deterministic, score-adaptive rule. The selected batch \(S_t\) is \(S_t^{\rm Q}\) for DriftNC-Q and \(S_t^{\rm F}\) for DriftNC-F.

\section{Experimental Settings}
\subsection{Research Questions}

Our evaluation studies how controlling new-family discovery changes both selected batch composition and later adaptation. 
We study three research questions (RQs):
\textbf{RQ1}: How does DriftNC control new-family discovery in held-out-family evaluation and monthly adaptation? 
\textbf{RQ2}: How does stronger discovery-oriented selection affect long-term adaptation under a fixed annotation budget? 
\textbf{RQ3}: Which design choices shape these effects, and what selection-time overhead does DriftNC introduce?
Within each comparison, data splits, annotation budgets, learner updates, and all other experimental factors are matched; only the tested component changes.

\begin{table*}[!t]
    \centering
    \caption{Drebin held-out-family discovery. DriftNC-F reports full-pool AUC and Acc@100; DriftNC-Q reports Acc@100 at \(q=0.10\) and \(q=1.00\). Values are mean\(\pm\)standard deviation, and \(\Delta\)Base is paired percentage-point change. $^{*}p<0.05$, $^{***}p<0.001$ after Holm correction.}
    \label{tab:drebin-heldout-core}
    \footnotesize
    \setlength{\tabcolsep}{1.5pt}
    \begin{tabular*}{\textwidth}{@{\extracolsep{\fill}}lcccccccc@{}}
        \toprule
        & \multicolumn{4}{c}{DriftNC-F soft fusion}
        & \multicolumn{4}{c}{DriftNC-Q hard quota} \\
        \cmidrule(lr){2-5}\cmidrule(lr){6-9}
        & \multicolumn{2}{c}{AUC}
        & \multicolumn{2}{c}{Acc@100}
        & \multicolumn{2}{c}{Acc@100, $q=0.10$}
        & \multicolumn{2}{c}{Acc@100, $q=1.00$} \\
        \cmidrule(lr){2-3}\cmidrule(lr){4-5}\cmidrule(lr){6-7}\cmidrule(lr){8-9}
        Learner & Score & $\Delta$Base & Score & $\Delta$Base & Score & $\Delta$Base & Score & $\Delta$Base \\
        \midrule
        Transcendent
          & \textbf{96.53\(\pm\)0.57}
          & \textbf{\gain{$+7.88^{***}$}}
          & \textbf{97.88\(\pm\)0.67}
          & \textbf{\gain{$+30.32^{***}$}}
          & 69.27\(\pm\)2.86
          & \gain{$+1.71^{*}$}
          & \textbf{97.75\(\pm\)0.84}
          & \gain{$+30.20^{***}$} \\
        CADE
          & 91.13\(\pm\)1.60
          & \neutral{$+0.00$}
          & 69.15\(\pm\)10.01
          & \gain{$+0.18$}
          & 69.05\(\pm\)10.10
          & \gain{$+0.08$}
          & 69.05\(\pm\)10.10
          & \gain{$+0.08$} \\
        DREAM
          & 95.81\(\pm\)0.90
          & \loss{$-0.68$}
          & \textbf{98.68\(\pm\)0.57}
          & \gain{$+0.15$}
          & \textbf{95.55\(\pm\)1.46}
          & \loss{$-2.98$}
          & 58.90\(\pm\)13.95
          & \loss{$-39.63$} \\
        DRMD
          & 88.09\(\pm\)2.20
          & \loss{$-2.88$}
          & 88.63\(\pm\)7.08
          & \gain{$+2.80$}
          & 85.63\(\pm\)7.72
          & \loss{$-0.20$}
          & 83.60\(\pm\)8.49
          & \loss{$-2.23$} \\
        \midrule
        Mean
          & \textbf{92.89}
          & \textbf{\gain{$+1.08$}}
          & \textbf{88.58}
          & \textbf{\gain{$+8.36$}}
          & 79.87
          & \loss{$-0.35$}
          & 77.33
          & \loss{$-2.89$} \\
        \bottomrule
    \end{tabular*}
\end{table*}

\subsection{Datasets and Protocols}

\textbf{Drebin held-out families.} We follow the held-out protocol of CADE \cite{yang2021cade}, also used by DREAM \cite{he2025dream}. 
We hold out each of eight families in turn. 
For held-out family \(g\), all samples from \(g\) enter the test set;
the remaining families are time-ordered and split 80:20 into training and known-family test sets. 
Representation fitting and score normalization use training and pool features; held-out labels are reserved for evaluation.

\textbf{APIGraph monthly adaptation.} APIGraph contains 1,159-dimensional binary API-semantic features \cite{zhang2020apigraph}. Following time-aware evaluation \cite{pendlebury2019tesseract,chen2023continuous}, we train on 2012 (30,533 applications; 3,061 malware from 105 families) and process 72 monthly pools from 2013-01 to 2018-12 (289,782 applications; 27,743 malware). 
Each month, a learner predicts the pool, selects \(B\) applications, receives the binary and family label of each annotated sample, and updates its model for adaptation. 
Metrics are measured before adaptation. 

\subsection{Learners and Representations}

\textbf{Held-out representations.} The Drebin study evaluates representations from Transcendent \cite{barbero2022transcendent}, CADE \cite{yang2021cade}, DREAM \cite{he2025dream}, and a DRMD classifier representation trained for 20 epochs \cite{mcfadden2026drmd}. DriftNC obtains native embeddings from the Transcendent MLP, the CADE encoder, the DREAM explanatory encoder, and the penultimate DRMD actor layer. We do not include HCC in this held-out study because the task follows the CADE/DREAM inter-class new-family protocol. DREAM characterizes HCC as an intra-class drift detector whose design is not directly compatible with this classifier-based held-out protocol \cite{he2025dream}. For DRMD, the actor is trained once for known-family classification and then frozen.

\textbf{Monthly adaptation learners.} The study uses Transcendent, HCC, CADE, and DRMD, spanning nonconformity, hierarchical contrastive learning, contrastive distance, and uncertainty \cite{barbero2022transcendent,chen2023continuous,yang2021cade,mcfadden2026drmd}. We do not run DREAM in monthly APIGraph adaptation because DREAM relies on explicit malicious-behavior concept labels. APIGraph provides API-semantic features, binary labels, and family labels, with no behavior-concept labels \cite{zhang2020apigraph,he2025dream}. Each learner retains its original detector, base score, and update rule.

\subsection{Experimental Configuration}

\textbf{Control configurations.} The strength \(\alpha\) controls the contribution of the ETF projection; \(\alpha=0\) retains the native embedding. The reported APIGraph quota-control and ablation results use \(B=100\) and \(\alpha=0.35\). For discovery control, DriftNC-F varies \(\beta\in\{0,0.25,0.50,0.75,1\}\), and DriftNC-Q varies \(q\in\{0,0.10,0.20,0.35,0.50,0.675,1\}\).

\textbf{Score and geometry ablations.} We compare the MAD-normalized discovery score with a nearest-prototype distance score. Drebin uses these score forms for held-out ranking. APIGraph reports the corresponding DRMD variants for Native+ETF and ETF-only spaces at \(B=100,q=0.10,\alpha=0.35\), and compares family+benign geometry labels with binary geometry labels.

\textbf{Repetitions and statistics.} All configurations use five random seeds and run on NVIDIA GeForce RTX 5090 GPUs. Tables report the mean and standard deviation over repetitions. When significance markers are shown, they use paired \(t\)-tests with Holm correction.

\subsection{Metrics and Statistical Tests}

\textbf{Held-out discovery.} Following DREAM \cite{he2025dream}, each held-out family defines a binary task. We report receiver operating characteristic area under the receiver operating characteristic curve (AUC) over full-pool rankings under DriftNC-F and \(\mathrm{Acc@100}=\mathrm{TP@100}/100\).

\textbf{Monthly discovery and adaptation.} \(N_{\rm disc}\) and \(G_{\rm disc}\) count selected samples and distinct families, respectively, whose families are absent immediately before a round. Because \(G_{\rm disc}\) counts each family once, repeated selections from the same unseen family can
increase \(N_{\rm disc}\) without increasing family coverage. We also report the three-part allocation to new-family discovery, new-family consolidation, and known-family adaptation, with benign selections counted separately, and \(P_{\rm mal}\), the selected-malware proportion within the annotation budget.
Overall utility is measured by F1 area under time (F1-AUT)~\cite{pendlebury2019tesseract}. New-family malware recovery delay is measured by average new malware-family lifetime (ANMFL)~\cite{wang2026falcon}.
\space

\section{Evaluation}
\subsection{RQ1: New-Family Discovery}

DriftNC controls how strongly selection follows the discovery score. Held-out evaluation measures whether the discovery score improves new-family ranking, and monthly adaptation measures whether changing this control alters the number of discovered families over time.

\textbf{Held-Out Ranking.}
Table~\ref{tab:drebin-heldout-core} shows that DriftNC-F raises mean Acc@100 by \(8.36\) points over Base and gives the largest gain on Transcendent (\(+30.32\)). DriftNC-Q gives a similar Transcendent gain at \(q=1.00\) (\(+30.20\)). CADE changes little, DREAM drops under discovery-only Q, and DRMD loses AUC, showing that the value of the discovery score depends on the learner embedding.

\textbf{Top-\(B\) and Full-Pool Ranking.}
Table~\ref{tab:drebin-heldout-core} separates full-pool AUC from Acc@100 at the annotation-budget depth. DriftNC-F improves mean AUC by \(+1.08\) points but mean Acc@100 by \(+8.36\) points, indicating that its larger effect occurs near the top of the ranking. DRMD further illustrates this distinction: Acc@100 increases by \(+2.80\), whereas AUC decreases by \(-2.88\). Improved prioritization within the annotation budget
therefore does not necessarily imply better ordering over the entire pool.
\begin{figure}[tbp]
    \centering
    \includegraphics[width=\columnwidth]{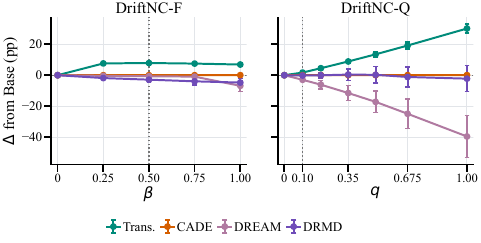}
    \caption{Drebin discovery-control effects. Curves show paired changes as \(\beta\) or \(q\) increases use of the discovery score; error bars show standard deviation.}
    \label{fig:drebin-heldout-controls}
\end{figure}

\textbf{Control Parameters.}
Figure~\ref{fig:drebin-heldout-controls} shows that increasing \(\beta\) or \(q\) changes how strongly selection follows the discovery score. Small quotas keep held-out behavior close to Base, while the \(q=1.00\) endpoint separates learners whose embeddings benefit from the discovery score from those that do not.

\textbf{Monthly Family Discovery.}
At \(q=0.10\), DriftNC-Q increases the number of discovered families for all four APIGraph learners: Transcendent (\(+16.6\)), HCC (\(+8.6\)), DRMD (\(+8.0\)), and CADE (\(+2.7\)). Larger quotas mainly raise \(G_{\rm disc}\) for Transcendent and DRMD; CADE and HCC peak at moderate or low quotas.

\subsection{RQ2: Long-Term Adaptation}

Increasing discovery-oriented selection has learner-dependent long-term adaptation value. Table~\ref{tab:apigraph-three-part} shows that the effect depends on how the selected budget is split among new-family discovery, new-family consolidation, known-family adaptation, and benign samples.

\begin{table*}[!t]
    \centering
    \caption{APIGraph DriftNC-Q quota-control effects. Values show paired changes from Base; \(\Delta\)F1-AUT is in percentage points, \(\Delta P_{\rm mal}\) is the selected-malware proportion change relative to the annotation budget, and \(\Delta N_{\rm state}=(\Delta N_{\rm disc},\Delta N_{\rm cons},\Delta N_{\rm known})\).}
    \label{tab:apigraph-three-part}
    \footnotesize
    \setlength{\tabcolsep}{0.5pt}
    \begin{tabular*}{\textwidth}{@{\extracolsep{\fill}}lcccccclcccccc@{}}
        \toprule
        \multicolumn{7}{c}{Distance-oriented learners} & \multicolumn{7}{c}{Uncertainty-oriented learners} \\
        \cmidrule(lr){1-7}\cmidrule(lr){8-14}
        Learner & $q$ & $\Delta$\shortstack{F1-\\AUT} & $\Delta$ANMFL & $\Delta G_{\rm disc}$ & $\Delta P_{\rm mal}$ & $\Delta N_{\rm state}$ & Learner & $q$ & $\Delta$\shortstack{F1-\\AUT} & $\Delta$ANMFL & $\Delta G_{\rm disc}$ & $\Delta P_{\rm mal}$ & $\Delta N_{\rm state}$ \\
        \midrule
        CADE & 0.10 & \(+0.62\) & \(+0.04\) & \(+2.7\) & \loss{\(\mathbf{+4.9}\)} & \((+20,+32,+300)\) & Trans. & 0.10 & \(-0.14\) & \gain{\(\mathbf{-0.15}\)} & \loss{\(\mathbf{+16.6}\)} & \loss{\(\mathbf{+6.0}\)} & \((+14,+264,+158)\) \\
         & 0.20 & \(+0.94\) & \(+0.37\) & \(+1.3\) & \(+7.3\) & \((-10,+221,+314)\) &  & 0.20 & \gain{\(\mathbf{-0.11}\)} & \(-0.05\) & \(+22.6\) & \(+8.6\) & \((+27,+309,+282)\) \\
         & 0.35 & \(+0.08\) & \loss{\(\mathbf{+0.57}\)} & \(+0.0\) & \(+7.0\) & \((+1,+205,+299)\) &  & 0.35 & \(-0.34\) & \(+0.37\) & \(+28.8\) & \(+11.1\) & \((+33,+405,+359)\) \\
         & 0.50 & \gain{\(\mathbf{+2.08}\)} & \gain{\(\mathbf{-0.15}\)} & \gain{\(\mathbf{+7.3}\)} & \(+7.0\) & \((-10,+145,+370)\) &  & 0.50 & \(-0.42\) & \(+0.39\) & \(+31.2\) & \(+14.0\) & \((+33,+510,+464)\) \\
         & 0.675 & \loss{\(\mathbf{-0.02}\)} & \(+0.52\) & \(+4.7\) & \gain{\(\mathbf{+8.8}\)} & \((+8,+281,+344)\) &  & 0.675 & \loss{\(\mathbf{-0.79}\)} & \loss{\(\mathbf{+0.68}\)} & \(+34.0\) & \(+16.5\) & \((+53,+542,+592)\) \\
         & 1.0 & \(+0.40\) & \(+0.14\) & \loss{\(\mathbf{-3.3}\)} & \(+8.3\) & \((-35,+245,+387)\) &  & 1.0 & \(-0.67\) & \(+0.59\) & \gain{\(\mathbf{+36.0}\)} & \gain{\(\mathbf{+18.1}\)} & \((+58,+630,+613)\) \\
        \addlinespace[1pt]
        HCC & 0.10 & \(-0.00\) & \gain{\(\mathbf{-0.03}\)} & \gain{\(\mathbf{+8.6}\)} & \gain{\(\mathbf{+2.7}\)} & \((+40,+71,+85)\) & DRMD & 0.10 & \(-0.26\) & \gain{\(\mathbf{-0.48}\)} & \loss{\(\mathbf{+8.0}\)} & \loss{\(\mathbf{-0.6}\)} & \((+14,+2,-57)\) \\
         & 0.20 & \gain{\(\mathbf{+0.22}\)} & \(+0.06\) & \(+7.6\) & \(+1.6\) & \((+23,+44,+50)\) &  & 0.20 & \gain{\(\mathbf{-0.22}\)} & \(+0.15\) & \(+24.0\) & \(+14.7\) & \((+47,+362,+650)\) \\
         & 0.35 & \(-0.14\) & \(+0.37\) & \(+8.2\) & \(+1.0\) & \((+25,+54,-7)\) &  & 0.35 & \(-0.57\) & \(-0.06\) & \(+27.8\) & \(+24.4\) & \((+74,+604,+1075)\) \\
         & 0.50 & \(-0.12\) & \(+0.02\) & \(+6.4\) & \(-0.4\) & \((+24,-45,-7)\) &  & 0.50 & \(-0.62\) & \(+0.35\) & \(+38.0\) & \(+33.4\) & \((+66,+834,+1505)\) \\
         & 0.675 & \(-0.22\) & \loss{\(\mathbf{+0.83}\)} & \(-1.4\) & \(-2.4\) & \((+15,-59,-128)\) &  & 0.675 & \(-1.38\) & \(+0.72\) & \gain{\(\mathbf{+39.8}\)} & \(+43.7\) & \((+87,+1052,+2006)\) \\
         & 1.0 & \loss{\(\mathbf{-0.95}\)} & \(+0.54\) & \loss{\(\mathbf{-2.0}\)} & \loss{\(\mathbf{-4.0}\)} & \((+32,-120,-197)\) &  & 1.0 & \loss{\(\mathbf{-5.36}\)} & \loss{\(\mathbf{+2.65}\)} & \(+22.0\) & \gain{\(\mathbf{+59.6}\)} & \((+81,+1420,+2788)\) \\
        \bottomrule
    \end{tabular*}
\end{table*}

\textbf{Distance-Oriented Learners.}
CADE reaches its best controlled point at \(q=0.50\), improving F1-AUT by \(+2.08\), ANMFL by \(-0.15\), and \(G_{\rm disc}\) by \(+7.3\). This gain appears with positive \(N_{\rm cons}\) and \(N_{\rm known}\), showing that discovery still leaves samples for consolidation and known-family adaptation. HCC shows the same constraint more sharply: its best ANMFL occurs at \(q=0.10\), and larger quotas reduce \(N_{\rm cons}\) or \(N_{\rm known}\). These trends match contrastive learners, where samples near family boundaries help only when enough follow-up and known-family labels remain available.

\textbf{Uncertainty-Oriented Learners.}
For Transcendent and DRMD, increasing \(q\) often raises malware selections in all three roles, together with higher \(P_{\rm mal}\) and fewer benign selections. Both learners reach their best ANMFL at \(q=0.10\), where the increase in \(G_{\rm disc}\) is still modest. At \(q=1.00\), DRMD raises \(P_{\rm mal}\) by \(+59.6\) and drops F1-AUT by \(-5.36\). Since benign applications dominate monthly evaluation, losing labels near the binary boundary can hurt FP control even when more malware samples are selected.

%\textbf{Discovery needs follow-up adaptation.}
%Higher \(G_{\rm disc}\) alone does not imply better long-term adaptation. Its value depends on whether the remaining annotation budget preserves enough \(N_{\rm cons}\) for new-family consolidation, enough \(N_{\rm known}\) for known-family adaptation, and enough benign samples to maintain binary class balance. 
\textbf{Recovery Delay and Overall Utility.}
ANMFL and F1-AUT do not always move in the same direction.
At \(q=0.10\), Transcendent and DRMD shorten ANMFL by \(0.15\) and \(0.48\) months, respectively, while their F1-AUT changes are \(-0.14\) and \(-0.26\). 
In contrast, CADE at \(q=0.50\) improves both F1-AUT by \(+2.08\) and ANMFL by \(-0.15\).
Earlier new-family malware recovery is therefore one component of long-term adaptation, whereas F1-AUT also reflects performance over the full monthly stream.

\textbf{High-Quota Cases.}
The non-monotonic trends at high \(q\) in Table~\ref{tab:apigraph-three-part} arise from different learner-specific mechanisms. CADE reaches its best F1-AUT at \(q=0.50\), then selects fewer distinct new families at \(q=1.00\) even though selected malware remains high; selection summaries record filled quota parts with no fallback, pointing to warm-update sensitivity rather than an allocation failure. HCC also drops at high \(q\) because the native pseudo-loss is removed and both \(N_{\rm cons}\) and \(N_{\rm known}\) fall, which may hurts its hierarchical contrastive learning. DRMD gives the clearest class-balance boundary: pure discovery adds many malware samples but raises \(P_{\rm mal}\) by \(+59.6\), lengthens new-family malware recovery delay by \(+2.65\) months, and reduces F1-AUT by \(-5.36\).

Together, these results show that higher \(G_{\rm disc}\) alone does not imply better long-term adaptation. Its value depends on whether the remaining annotation budget preserves enough \(N_{\rm cons}\) for new-family consolidation, enough \(N_{\rm known}\) for known-family adaptation, and enough benign samples to maintain
binary class balance.
\subsection{RQ3: Design Choices and Selection-Time Overhead}
Tables~\ref{tab:score-form-ablation} and~\ref{tab:drmd-space-ablation} show that score form and geometry labels change selected samples, while the added computation stays at selection time.

\begin{table}[!t]
    \centering
    \caption{Discovery score ablation. Top reports Drebin score-form ablation; bottom reports DRMD APIGraph variants against Base.}
    \label{tab:score-form-ablation}
    \footnotesize
    \setlength{\tabcolsep}{2.5pt}
    \begin{tabular*}{\columnwidth}{@{\extracolsep{\fill}}lcc@{}}
        \toprule
        Learner & \(\Delta\)F-AUC & \(\Delta\)Q-Acc@100 \\
        \midrule
        Transcendent & \loss{$-0.18$} & \loss{$-0.40$} \\
        CADE & \gain{$+5.55$} & \gain{$+2.93$} \\
        DREAM & \gain{$+1.81$} & \gain{$+2.88$} \\
        DRMD & \loss{$-1.46$} & \loss{$-5.43$} \\
        \bottomrule
    \end{tabular*}
    \vspace{1pt}

    \setlength{\tabcolsep}{0.0pt}
    \begin{tabular*}{\columnwidth}{@{\extracolsep{\fill}}lccccc@{}}
        \toprule
        Variant & \(\Delta\)\shortstack{F1-\\AUT} & \(\Delta\)ANMFL & \(\Delta G_{\rm disc}\) & \(\Delta P_{\rm mal}\) & \(\Delta N_{\rm state}\) \\
        \midrule
        N+ETF disc. & \loss{$-0.26$} & \gain{$-0.48$} & \gain{$+8.0$} & \loss{$-0.6$} & \((+14,+2,-57)\) \\
        N+ETF near. & \loss{$-0.11$} & \gain{$-0.46$} & \gain{$+11.0$} & \gain{$+1.2$} & \((+27,+2,+58)\) \\
        ETF near. & \loss{$-0.19$} & \gain{$-0.65$} & \gain{$+34.4$} & \gain{$+5.9$} & \((+63,+190,+174)\) \\
        \bottomrule
    \end{tabular*}
\end{table}

\textbf{Score Form.} 
The effect of nearest-prototype distance is learner-dependent. In Drebin held-out evaluation, it improves CADE (\(+5.55\) F-AUC) and DREAM (\(+1.81\) F-AUC), and reduces Transcendent and DRMD. On APIGraph, ETF-only nearest distance adds \(+34.4\) discovered families, keeps all three allocation terms positive, and changes F1-AUT by only \(-0.19\). The score form therefore changes which samples the discovery score prioritizes.

\begin{table}[!t]
    \centering
    \caption{DRMD geometry-label ablation. Values show changes from Base. F+B denotes family+benign labels, Bin. denotes binary labels, Ctrl. denotes DriftNC-Q or DriftNC-F, and \(\Delta N_{\rm state}=(\Delta N_{\rm disc},\Delta N_{\rm cons},\Delta N_{\rm known})\).}
    \label{tab:drmd-space-ablation}
    \footnotesize
    \setlength{\tabcolsep}{0.0pt}
    \begin{tabular*}{\columnwidth}{@{\extracolsep{\fill}}lcccccc@{}}
        \toprule
        Geom. & Ctrl.
        & \(\Delta\)\shortstack{F1-\\AUT}
        & \(\Delta\)ANMFL
        & \(\Delta G_{\rm disc}\)
        & \(\Delta P_{\rm mal}\)
        & \(\Delta N_{\rm state}\) \\
        \midrule
        F+B & Q
          & \loss{$-0.14$}
          & \textbf{\gain{$-0.50$}}
          & \gain{$+9.6$}
          & \gain{$+0.3$}
          & \((+18,-15,+20)\) \\
        F+B & F
          & \loss{$-0.25$}
          & \gain{$-0.06$}
          & \gain{$+1.2$}
          & \loss{$-1.2$}
          & \((+12,-56,-40)\) \\
        Bin. & Q
          & \loss{$-0.22$}
          & \gain{$-0.29$}
          & \textbf{\gain{$+19.4$}}
          & \gain{$+6.7$}
          & \((+42,+150,+290)\) \\
        Bin. & F
          & \textbf{\gain{$+0.17$}}
          & \gain{$-0.29$}
          & \gain{$+3.4$}
          & \gain{$+0.5$}
          & \((+30,-9,+12)\) \\
        \bottomrule
    \end{tabular*}
\end{table}

\textbf{Geometry Labels.} 
Table~\ref{tab:drmd-space-ablation} shows that no single geometry control combination dominates all objectives. 
Family+benign geometry with DriftNC-Q gives the largest ANMFL reduction (\(-0.50\)), binary geometry with DriftNC-Q gives the largest increase in \(G_{\rm disc}\) (\(+19.4\)), and binary geometry with DriftNC-F is the only reported configuration with a positive F1 area under time (F1-AUT) change (\(+0.17\)). These results separate the
effects of the two design choices: family-aware geometry favors new-family recovery, binary geometry favors broader discovery, and soft score fusion better preserves overall utility in this ablation.

\textbf{Selection-Time Overhead.} DriftNC does not add detector training, change the label space, or modify the learner update rule. Let \(n_t=|L_t|\), \(m_t=|U_t|\), \(d\) be the native embedding dimension, \(C_t\) the number of observed geometry classes, and \(D_t=d+C_t\) the NC-shaped dimension. After the learner produces embeddings, fitting the ridge projection costs \(O(n_td^2+n_tdC_t+d^3+d^2C_t)\), projection costs \(O((n_t+m_t)dC_t)\), and prototype scoring costs \(O(m_tC_tD_t)\). DriftNC-Q and DriftNC-F then use top-\(B\) ranking over existing scores. The added storage is \(O(dC_t+C_tD_t)\), mainly for the projection and prototypes, so the overhead grows with the monthly pool and observed families rather than with network depth or update epochs.

\section{Discussion and Limitations}
\textbf{Balancing new-family discovery.}
The objective of discovery-oriented selection is not to maximize new-family coverage in isolation, but to improve discovery without exhausting the labels needed for post-discovery consolidation, known-family adaptation, and benign samples required for false-positive control. The useful operating point is therefore learner- and stream-dependent: increasing discovery is beneficial only while the remaining budget preserves sufficient follow-up adaptation and binary class balance. DriftNC-Q makes this trade-off explicit through a fixed discovery quota, whereas DriftNC-F realizes a softer, pool-dependent balance through score fusion. A larger discovery allocation may still be justified when missing rare new families is particularly costly, but it should be treated as a deliberate shift in adaptation priorities rather than a universally better setting.

\textbf{Adaptive Discovery Allocation.}
DriftNC-Q and DriftNC-F use global control parameters, whereas experiments shows that the useful operating point varies across learners and stream periods. A future controller could adapt \(q\) or \(\beta\) using recent \(G_{\rm disc}\), the observed allocations to \(N_{\rm cons}\) and \(N_{\rm known}\), and the selected-malware proportion \(P_{\rm mal}\). This extension would formulate discovery control as an online budget-allocation problem. Its main difficulty
is delayed feedback: family label and the three malware roles become available only after annotation, so the controller must update from previous rounds rather than current pool labels.

\textbf{Limitations.} DriftNC inherits family-label errors and cannot repair strong overlap between new and known families. Most monthly adaptation utility differences remain directional after correction. The space ablation shows that ETF-only geometry can increase \(G_{\rm disc}\); concatenation preserves native information. NC-inspired geometry therefore provides a controllable source for the discovery score, and by itself is insufficient for long-term improvement.

\section{Conclusion}
We introduce DriftNC, a selection-only plug-in that controls new-family discovery for long-term malware adaptation under a fixed annotation budget. 
DriftNC constructs an NC-inspired discovery score and controls its use through hard quota (DriftNC-Q) or soft score fusion (DriftNC-F). 
Held-out-family experiments on Drebin show that DriftNC-F increases mean Acc@100 from \(80.2\%\) to \(88.6\%\).
Monthly adaptation on APIGraph further shows that modest discovery allocation can increase new-family discovery and shorten recovery delay, whereas discovery-only selection reduces F1-AUT by \(5.36\) points. 
These results show that new-family discovery should be controlled rather than maximized.

\small
\bibliography{references}

\end{document}